%% file: main.tex
\pdfoutput=1
\documentclass[
  10pt,
  aps,
  prd,
  twocolumn,
  superscriptaddress,
  nofootinbib,
  longbibliography,
  floatfix
]{revtex4-2}

\usepackage{orcidlink}
\usepackage{amsmath,amssymb,bm}
\usepackage{graphicx}
\usepackage{booktabs}
\usepackage{dcolumn}
\usepackage{xcolor}
\usepackage{hyperref}
\usepackage{microtype}
\hypersetup{colorlinks=true,citecolor=blue,linkcolor=blue,urlcolor=blue}

\newcommand{\Mc}{\mathcal{M}}
\newcommand{\chieff}{\chi_{\rm eff}}
\newcommand{\chip}{\chi_p}
\newcommand{\dd}{\mathrm{d}}
\newcommand{\ii}{\mathrm{i}}
\newcommand{\Msun}{M_\odot}
\newcommand{\gcc}{\mathrm{g\,cm^{-3}}}
\newcommand{\rinj}{\rho_{\rm res}^{\rm inj}}
\newcommand{\rfit}{\rho_{\rm res}^{\rm fit}}

\begin{document}

\title{Gas dynamical friction imprints and spin-precession biases in LISA intermediate-mass black hole binaries in AGN disks}

\author{Banibrata Sarkar\,\orcidlink{0009-0002-0492-4297}}
\email{banibratasarkar1999@gmail.com}
\affiliation{Relativity and Cosmology Research Centre, Department of Physics,
Jadavpur University, Kolkata 700032, India}

\author{Soumen Mondal}
\affiliation{Relativity and Cosmology Research Centre, Department of Physics,
Jadavpur University, Kolkata 700032, India}

\author{Prasad Basu\,\orcidlink{0000-0002-8335-5805}}
\email[Corresponding author: ]{prasadcsp@gmail.com}
\affiliation{Department of Physics, Cotton University, Guwahati,
Assam 781001, India}

\date{\today}

\begin{abstract}
We study how gaseous dynamical friction in active galactic nucleus (AGN) disks affects the recovery of intermediate-mass binary black hole (IMBBH) parameters with LISA. We fit generic-spin \texttt{IMRPhenomXPHM} vacuum waveforms to zero-noise signals that include the phase shift due to dynamical friction. The fits retain the full nonlinear dependence of the waveform on the binary parameters. Changes in the masses and precession parameters account for much of the gas-induced dephasing. The recovered primary spin has a smaller in-plane component and a larger aligned component. The aligned spin of the secondary decreases while the effective inspiral spin remains nearly unchanged. The chirp-mass bias reaches $4.4$ Fisher widths at a gas density of $10^{-12}\thinspace\mathrm{g}\thinspace\mathrm{cm}^{-3}$. The two lightest binaries exhibit chirp-mass biases of $1.45$ and $2.17$ Fisher widths at the same gas density while residual signal-to-noise ratios (SNRs) stay below unity, hence the vacuum fit is indistinguishable from the signal.  Linear bias estimates reproduce the fitted shifts only for the heaviest binaries in the precessing configuration studied here. We also study how well LISA can constrain the gas density when dynamical friction is included in the waveform model. Precession reduces the Fisher uncertainty on the gas density by a factor of $1.5$--$1.6$ relative to matched aligned-spin binaries at equal SNR. Higher harmonics provide little additional improvement. The biases in the individual spins are particularly relevant to studies of binary formation channels. Our results show that the distinguishability of environmental effects alone is insufficient to assess their impact on astrophysical inference.
\end{abstract}
\maketitle

\section{Introduction}
\label{sec:intro}

The Laser Interferometer Space Antenna (LISA) will observe intermediate-mass
black hole (IMBH) binaries for years before merger, accumulating the phase
coherence needed to detect weak secular perturbations of the inspiral
\cite{LISA2024,Greene2020,LISAAstrophysics2023,Bellovary2019}.  Active galactic nucleus (AGN) disks are a natural
site for such systems~\cite{Bartos2017}: gas-assisted capture, migration, and hierarchical mergers
can build black holes into the intermediate-mass range
\cite{McKernan2017,Gayathri2021,Vaccaro2026,McKernan2012,Yang2019,Xue2025}, and gaseous dynamical friction can
itself bind black holes into binaries \cite{DeLaurentiis2022,Qian2023,Tagawa2020}. The
disk also leaves imprints on the spin magnitudes and misalignments of the merging
population \cite{Cook2025,McKernanFord2023,Bhaskar2023,Vajpeyi2022}.

The surrounding gas also modifies the gravitational waveform in the LISA
band~\cite{Barausse2014,Speri2023,Lyu2026Density}. Gaseous dynamical
friction~\cite{Ostriker1999,KimKim2007}, accretion~\cite{Caputo2020}, and
disk-driven migration torques~\cite{Kocsis2011,Garg2022Gas} introduce phase
corrections at negative effective post-Newtonian (PN) orders, and the resulting
dephasing accumulates over the low-frequency inspiral
\cite{CardosoMaselli2020,Takatsy2025}. When these terms are left out of the
waveform model, they can bias the inferred source parameters
\cite{Toubiana2021,Sberna2022,CanevaSantoro2024,RoyVicente2025}. Deviations from
general relativity also enter the inspiral phase as terms at definite PN orders, as
in the parametrized post-Einsteinian framework~\cite{YunesPretorius2009}, so an
unmodeled environment can be mistaken for such a deviation
\cite{Barausse2014,Toubiana2021,Gupta2025FalseGR}. The size of this confusion has
been assessed for LISA massive black hole binaries
\cite{Garg2024Systematics,Copparoni2026}.
Hydrodynamical simulations refine the phase evolution beyond stationary
prescriptions \cite{Garg_2025,Garg2026Gas,Derdzinski2021,Copparoni2025Torques}.
Together, these results raise a general issue for gravitational-wave inference:
the accuracy with which the intrinsic properties of a binary can be recovered when
its signal carries an environmental effect that the analysis does not model.

Assessing this accuracy requires more than a test of whether the environmental
signal can be told apart from a vacuum one. In a fit with a vacuum template, the
binary parameters can shift to absorb part of the environmental contribution. A
small residual between the environmental signal and the best-fitting vacuum waveform
therefore does not guarantee accurate parameters: the inferred parameters can be
displaced appreciably while the residual stays too small to reveal the environment.
Such a displacement is known as a stealth bias. The term was introduced for
deviations from general relativity that are too small to detect but still bias the
inferred parameters~\cite{VallisneriYunes2013}, and an unmodeled environment can act
in the same way. A
residual well above unity shows instead that the vacuum model cannot reproduce the
environmental signal~\cite{Lindblom2008}. The parameter shift and the residual left
after refitting are thus complementary measures of an environmental effect, and
they have to be examined together.

The size of these biases, and the parameters that carry them, depend on the
freedom of the waveform model, in particular on the treatment of the spins. An
aligned-spin template allows only the spin components along the orbital angular
momentum, which enter the phase from 1.5PN order. A secular phase term at negative
PN order must then be absorbed mainly by the masses, the aligned spins, and the
coalescence time and phase. The spin orientation of a detected source is not known
in advance, however, and in AGN disks the gas affects both the magnitudes and the
misalignments of the spins of merging black holes
\cite{Cook2025,McKernanFord2023,Bhaskar2023}, so a detected source may well be
precessing. A generic-spin template adds the spin tilts and their relative azimuth.
These drive the precession of the orbital plane, which modulates the amplitude and
phase over many precession cycles during a multiyear observation, and together with
the effective precession spin $\chip$ they give the template further ways to absorb
an environmental phase. The resulting shifts matter astrophysically, because spin
magnitudes and misalignments are among the main observables used to identify
formation channels~\cite{Rodriguez2016,Farr2017,Vitale2017,GerosaFishbach2021}.

A separate question concerns the accuracy of the methods used to forecast such
biases. The usual tool is the linear projection of Cutler and Vallisneri
\cite{CutlerVallisneri2007}, which projects the waveform error onto the tangent
space of the vacuum model at the true parameters. It is standard and efficient, and
it is accurate when the waveform responds linearly over the predicted displacement.
This condition needs checking when the environmental phase is appreciable: for
dynamical friction, the phase accumulated in a four-year observation already reaches
about a radian at the densities where the
environment first becomes measurable. The likelihood surfaces of long precessing
signals also contain curved degeneracy regions, along which a local linear expansion
holds only over short distances~\cite{Vallisneri2008}. In addition, the projection
comes in two forms that agree to first order in the phase but linearize the vacuum
model differently, one in the complex strain and one in its phase
\cite{CutlerVallisneri2007}. At finite phase, these estimates need not agree with
each other or with the actual best-fit shifts. Nonlinear fits are needed to
establish where the projections are valid, and they also give the residual after
refitting.

Related systematics have been studied in several settings. Comparisons of
precessing waveform models identify modeling systematics in the precession sector
\cite{MacUilliam2024}, Refs.~\cite{Yi2025,Yi2026} quantify the systematic
effects of omitting higher harmonics for nonprecessing LISA binaries, and
Ref.~\cite{DuttaRoy2025} gives aligned-spin Fisher forecasts of the gas density and
of the parameter biases for IMBH binaries in AGN disks. These studies treat the precession sector,
the higher harmonics, and the environmental phase separately. Their joint effect on
parameter recovery has not yet been examined for these sources, and the accuracy of linear bias estimates for long precessing signals
remains to be tested against nonlinear parameter recovery.

In this work we study how gaseous dynamical friction affects the parameter
estimation of quasicircular IMBH binaries in AGN disks observed by LISA. We model
the vacuum signal with the precessing \texttt{IMRPhenomXPHM} waveform
\cite{Pratten2021} and apply the leading dynamical friction phase
\cite{Toubiana2021,DuttaRoy2025} to each coprecessing harmonic at its own orbital
frequency. The binaries have source-frame total masses of $300$--$8000\,\Msun$, mass
ratio 2, and precessing spins, and we consider ambient gas densities from
$10^{-14}$ to $10^{-8}\,\gcc$. We first determine how much of the environmental
signal remains after a vacuum fit and how the resulting shifts are distributed among
the masses and the spin degrees of freedom. To do so, we fit the vacuum model to
zero-noise environmental injections up to $10^{-12}\,\gcc$ and at three denser
points, varying eleven parameters that include both spin vectors. We then compare
the fitted shifts with both forms of the linear projection. Finally, we determine how
precisely the density is measured when the phase is included in the model, and we
use matched binaries at $1000$ and $5000\,\Msun$, with fixed aligned spin components
and signal-to-noise ratio (SNR), to separate the roles of precession and higher
harmonics.

We find that the masses and the precession sector absorb much of the phase. At
$10^{-12}\,\gcc$ the chirp mass moves by several Fisher widths, and the spins shift
in a way that leaves the effective spin almost unchanged. For the two lightest
binaries the residual after refitting falls below unity, so these displaced fits are
candidate stealth biases, and at this density the linear projections reproduce the
fitted shifts only for the heaviest binaries. Precession sharpens the density
measurement at equal SNR, whereas higher harmonics add little. The quoted statistical uncertainties are Fisher-matrix
estimates, and we have not performed a full Bayesian analysis.

Section~\ref{sec:setup} summarizes the model and the analysis,
Sec.~\ref{sec:results} presents the results, and Sec.~\ref{sec:discussion}
discusses them.
Appendix~\ref{app:numerics} collects the harmonic-track and convergence tests,
Appendix~\ref{app:lsa} tests the validity of the linear approximations, and
Appendix~\ref{app:fits} documents the nonlinear fits and the secondary-spin shifts.

\section{Model and analysis}
\label{sec:setup}

\subsection{Source and vacuum waveform}
\label{sec:waveform}

The binary parameters are listed in Table~\ref{tab:setup}.  We use the source-frame
chirp mass $\Mc$ and mass ratio $q=m_1/m_2\geq1$ as mass variables.  With the
orbital angular momentum along $z$ at the reference frequency and the primary
spin in the $x$--$z$ plane, the spins are
$\bm\chi_1=\chi_1(\sin\theta_1,0,\cos\theta_1)$ and
$\bm\chi_2=\chi_2(\sin\theta_2\cos\phi_{12},\sin\theta_2\sin\phi_{12},\cos\theta_2)$.
We take the effective spins~\cite{Racine2008,Schmidt2015}
\begin{equation}
 \begin{split}
 \chieff&=\frac{m_1\chi_1\cos\theta_1+m_2\chi_2\cos\theta_2}{M},\\
 \chip&=\frac{\max(A_1S_{1\perp},A_2S_{2\perp})}{A_1m_1^2},
 \end{split}
 \label{eq:spins}
\end{equation}
with $A_1=2+3m_2/(2m_1)$, $A_2=2+3m_1/(2m_2)$, and $S_{i\perp}=m_i^2\chi_i\sin\theta_i$,
together with the aligned and in-plane components $\chi_{iz}$ and $\chi_{i\perp}$.
For the injection the primary branch of $\chip$ dominates
($A_1S_{1\perp}\simeq2.7A_2S_{2\perp}$).  Angles refer to the reference frequency
$f_{\rm ref}=\max(10^{-2}\,{\rm Hz},f_{\rm low})$.

\input{tables/setup.tex}

The vacuum signal is \texttt{IMRPhenomXPHM} \cite{Pratten2021} in LALSuite
\cite{LALSuite} with the two-spin multiple-scale-analysis (MSA) precession angles
\cite{Chatziioannou2017} (\texttt{PhenomXPrecVersion=223}).  The
model twists up the coprecessing modes $(\ell,|m'|)=(2,2),(2,1),(3,3),(3,2),(4,4)$ of
\texttt{IMRPhenomXHM} \cite{GarciaQuiros2020,Hannam2014}.  Because the rotation is
linear in the coprecessing modes, the polarizations split exactly into harmonic
tracks labeled by $|m'|$,
\begin{equation}
 \tilde h_A(f)=\sum_{m'=1}^{4}\tilde h_A^{(m')}(f),\qquad A\in\{+,\times\},
 \label{eq:tracks}
\end{equation}
which we generate separately with the \texttt{ModeArray} option; their sum
reproduces the all-mode polarizations to $10^{-16}$.  Track $m'$ at Fourier
frequency $f$ is emitted when the orbital frequency is $f/m'$.  At
$M=5000\,\Msun$ the tracks $|m'|=1,2,3,4$ carry network SNRs
$0.78,\ 147.64,\ 3.87,\ 0.28$.  The coalescence time and phase enter as
$\tilde h_A\to\tilde h_A\exp(-2\pi\ii ft_c+\ii\phi_c)$.

\subsection{Dynamical friction phase}
\label{sec:dfphase}

Each black hole of the binary moves through the disk gas and gravitationally
focuses it into an overdense wake that trails the hole~\cite{Ostriker1999}. The
pull of the wake removes orbital energy, so the binary inspirals faster than in
vacuum. We adopt the leading dynamical friction phase of Toubiana \emph{et
al.}~\cite{Toubiana2021} [Eq.~(4)], in the form used for IMBH binaries in AGN
disks by Ref.~\cite{DuttaRoy2025} [Eq.~(1)],
\begin{align}
 \phi_{\rm DF}(f)&=
 -\frac{25\pi\rho_{\rm geo}(3\eta-1)\Mc_s^2}{739328\,\eta^2}\,
 \gamma_{\rm DF}(f)\left(\pi\Mc_zf\right)^{-16/3},
 \label{eq:dfphase}\\
 \gamma_{\rm DF}(f)&=-247\ln\frac{f}{100f_{\rm DF}}-39,
 \qquad f_{\rm DF}=\frac{c_s/c}{22\pi GM/c^3}.
 \label{eq:gammadf}
\end{align}
Here $F$ denotes the detector-frame orbital frequency of the binary, and
$f=2F$ is the frequency of the dominant quadrupole harmonic, which is the
Fourier frequency of that harmonic in the stationary-phase approximation.
The other symbols are $\eta=q/(1+q)^2$, the source-frame and detector-frame chirp
masses in units of time, $\Mc_s=G\Mc/c^3$ and $\Mc_z=(1+z)\Mc_s$, the source-frame
total mass $M$, and $\rho_{\rm geo}=G\rho$ for the effective gas density $\rho$, so
that $\rho_{\rm geo}\Mc_s^2$ is dimensionless. The sound speed $c_s$ enters only
through $f_{\rm DF}$ inside the logarithm, so the phase depends on it weakly.
We fix $c_s=10^{-2}c$ and evaluate $\gamma_{\rm DF}$ with the detector-frame
$f$ and the source-frame $f_{\rm DF}$, as written in
Refs.~\cite{Toubiana2021,DuttaRoy2025}.

LALSuite~\cite{LALSuite} returns frequency-domain polarizations
$\tilde h\propto e^{-\ii\Psi(f)}$, and in the stationary-phase approximation
$\dd^2\Psi/\dd f^2=2\pi/\dot f$. Because the drag increases $\dot f$, the
environmental factor is $e^{+\ii\phi_{\rm DF}}$. The implied fractional increase
of $\dot f$ at the start of the band is $5.1\times10^{-6}\text{--}3.3\times10^{-5}$
at $10^{-12}\,\gcc$ and $0.05\text{--}0.49$ at $10^{-8}\,\gcc$. The phase scales as
$\rho f^{-16/3}(a+b\ln f)$. Relative to the leading vacuum phase, which scales as
$f^{-5/3}$, this is a factor $f^{-11/3}\propto v^{-11}$ in the orbital velocity $v$,
a $-5.5$PN term. The correction is therefore largest at low frequencies, early in
the observation, and becomes negligible near merger. Because the four-year start
frequency obeys $\pi\Mc_zf_{\rm low}\propto\Mc_z^{3/8}$ (Sec.~\ref{sec:inference}),
the phase accumulated over the observation is nearly independent of mass: at
$10^{-12}\,\gcc$, $\phi_{\rm DF}(f_{\rm low})=1.34\text{--}1.61$\,rad for every mass.

Equation~\eqref{eq:dfphase} is the correction to the dominant harmonic, whose
phase is twice the orbital phase. At orbital frequency $F$ the orbital phase
therefore changes by $\phi_{\rm DF}(2F)/2$. Track $m'$ at Fourier frequency $f$
is emitted when $F=f/m'$ (Sec.~\ref{sec:waveform}), and its phase is $m'$ times
the orbital phase, so it acquires
$\phi_{m'}(f)=(m'/2)\,\phi_{\rm DF}(2f/m')$, which reduces to $\phi_{\rm DF}(f)$
for $m'=2$. The environmental waveform is
\begin{equation}
 \tilde h^{\rm env}_A(f)=\sum_{m'=1}^{4}\tilde h_A^{(m')}(f)\,e^{\ii\phi_{m'}(f)}.
 \label{eq:envwaveform}
\end{equation}
This keeps every vacuum amplitude and precession angle at fixed Fourier frequency
and gives each harmonic the dephasing of its orbital frequency; the precession
angles are not recomputed along the gas-modified trajectory
(Sec.~\ref{sec:discussion}).  As a check we also apply the common carrier phase
$e^{\ii\phi_{\rm DF}(f)}$ to every track.

\subsection{LISA response and Fisher analysis}
\label{sec:inference}

We consider a four-year LISA observation that ends at coalescence. At Newtonian
order, the dominant harmonic has the frequency
$f_{\rm low}=\pi^{-1}[5/(256T_{\rm obs})]^{3/8}\Mc_z^{-5/8}$ four years before
coalescence ($T_{\rm obs}=4\,$yr), so the orbital frequency at the start of the
observation is $f_{\rm low}/2$. Track $m'$ is therefore analyzed on
$[m'f_{\rm low}/2,f_{\max}]$, so that every harmonic covers the same four years.
We take $f_{\max}=0.1\,$Hz and a frequency resolution $\Delta f=2\times10^{-6}\,$Hz.
The detector noise is the sky- and polarization-averaged sensitivity $S_n$ of
Ref.~\cite{Robson2019} for the two independent low-frequency LISA channels,
including the confusion noise of unresolved Galactic binaries for a four-year
mission. This average replaces the time-dependent response of the orbiting
detector by one effective sensitivity, so the orbital modulation of the signal,
which carries sky-position information, is not modeled. We define the
track-resolved inner product as
\begin{equation}
 (a|b)=4\,{\rm Re}\sum_{m'=1}^{4}\sum_{A=+,\times}
 \int_{m'f_{\rm low}/2}^{f_{\max}}\frac{\tilde a_A^{(m')*}\tilde b_A^{(m')}}{S_n(f)}\,\dd f .
 \label{eq:inner}
\end{equation}
For stationary Gaussian noise the network SNR of a signal is $\rho_{\rm net}=(h|h)^{1/2}$,
and the log likelihood of data $d$ given a template $h$ is $-(d-h|d-h)/2$ up to a
constant. We omit products of different tracks, an oscillatory-averaging
approximation: distinct tracks have different time--frequency maps, and their
cross products oscillate rapidly. This approximation of the likelihood is distinct
from a numerical choice: we differentiate each track before summing, which removes
the step dependence that appears when the summed strain is differentiated.
Appendix~\ref{app:numerics} tests both operations separately.

The extrinsically aligned residual measures how far the environment is from the
vacuum signal before any intrinsic parameter is adjusted:
$\rinj=\rho_{\rm net}(1-\mathcal O^2)^{1/2}$, where $\mathcal O$ is the overlap of the
environmental and vacuum signals at the injected parameters, maximized over time,
phase, and amplitude. It is the SNR of the part of the environmental signal that a
shift in time, phase, and amplitude cannot absorb. When it is below unity, the two
signals are indistinguishable in the sense of Ref.~\cite{Lindblom2008}.

The vacuum parameters are
\begin{equation*}
 \bm\vartheta=\{\ln\Mc,\ln q,\chi_1,\chi_2,\theta_1,\theta_2,\phi_{12},\iota,\ln D_L,t_c,\phi_c\},
\end{equation*}
where $\iota$ is the inclination of the orbital angular momentum to the line of
sight at $f_{\rm ref}$, $D_L$ is the luminosity distance, and $t_c$ and $\phi_c$ are
the coalescence time and phase; the environmental analysis adds $\ln\rho$. At high
SNR the likelihood is approximately Gaussian near its peak, with inverse covariance
given by the Fisher matrix~\cite{CutlerFlanagan1994,Vecchio2004}
$\Gamma_{ij}=(\partial_ih|\partial_jh)$, and the Fisher uncertainty of parameter
$\vartheta^i$ is $[(\Gamma^{-1})^{ii}]^{1/2}$. To this matrix we add
$\Gamma^{\rm prior}_{ij}$, broad Gaussian regularizers of widths
\begin{equation}
 \begin{split}
 &\sigma_{\chi_i}=1,\quad \sigma_{\theta_i,\phi_{12},\iota,\phi_c}=\pi,\quad
 \sigma_{\ln\Mc,\ln q,\ln D_L}=5,\\
 &\sigma_{t_c}=10^6\,{\rm s},\quad \sigma_{\ln\rho}=10,
 \end{split}
 \label{eq:priors}
\end{equation}
which keep the local problem regular and are not astrophysical priors.  The
derivatives are fourth-order finite differences of the logarithmic amplitude and
the unwrapped phase of each track, with steps chosen where the inferred
uncertainties and shifts are stable (Appendix~\ref{app:numerics}).

When the vacuum template omits part of the true signal, the best-fit vacuum
parameters move away from the true ones to absorb as much of the difference as they
can. To first order in this shift, the zero-noise maximum-likelihood estimate is
displaced by
  \begin{equation}
   \Delta\vartheta^i=(\Gamma^{-1})^{ij}\,(\partial_jh\,|\,h_{\rm env}-h),
   \label{eq:cv}
  \end{equation}
where all quantities are evaluated at the injected parameters and
$\Gamma$ excludes the prior regularization terms, corresponding to
a maximum-likelihood analysis~\cite{CutlerVallisneri2007}. We express the shift in
each intrinsic quantity $X$, including the derived spins in Eq.~\eqref{eq:spins},
in units of its Fisher uncertainty, $\Delta X/\sigma_X$. Here, $\sigma_X$ is
obtained by propagating the maximum-likelihood Fisher covariance evaluated at the
injected parameters through the derivatives $\partial X/\partial\vartheta^i$.

Equation~\eqref{eq:cv} is the full-difference form of the linear projection
[Eq.~(13) of Ref.~\cite{CutlerVallisneri2007}].  Because $h_{\rm env}$ differs from
$h$ only by the phase $\phi_{m'}$ of each track, the amplitude--phase form
[Eq.~(29) of Ref.~\cite{CutlerVallisneri2007}], used in Ref.~\cite{DuttaRoy2025},
replaces the waveform difference by its first-order phase term,
\begin{equation}
 \Delta\vartheta^i_{\rm AP}=(\Gamma^{-1})^{ij}\,(\partial_jh\,|\,\ii\phi_{m'}h),
 \label{eq:cvap}
\end{equation}
where $\ii\phi_{m'}h$ multiplies each track by its own phase.  Neither form approximates
the environmental model itself, whose amplitude is unchanged and whose phase differs by
$\phi_{m'}$; the forms agree to first order in $\phi_{m'}$ and differ in what is
linearized.  With $\Psi$ the phase of a track, Eq.~\eqref{eq:cv} linearizes the vacuum
model in the complex strain and is reliable only while
$\Delta\vartheta^j\partial_j\Psi\ll1$, whereas Eq.~\eqref{eq:cvap} linearizes it in the
phase; it requires $\Delta\vartheta^i\Delta\vartheta^j\partial_i\partial_j\Psi\ll1$
\cite{CutlerVallisneri2007} and a phase mismatch after the shift well below one radian.  At $10^{-12}\,\gcc$ the environmental phase at the start
of the band is $1.3$--$1.6\,$rad (Sec.~\ref{sec:dfphase}), so the two forms can differ;
we report both.

Throughout, ``$\sigma$'' labels this Fisher normalization. A displacement of several
such units does not by itself establish posterior exclusion of the true value.

\subsection{Nonlinear fits and distinguishability}
\label{sec:fits}

The zero-noise vacuum objective is
\begin{equation}
 \chi^2(\bm\vartheta)=(h_{\rm env}-h(\bm\vartheta)\,|\,h_{\rm env}-h(\bm\vartheta)).
 \label{eq:chi2}
\end{equation}
The search varies all eleven parameters within the numerical domain
$0\leq\chi_i\leq0.99$, $1\leq q\leq20$. The spin cap is an imposed search limit,
not the full physical Kerr bound. We denote the lowest objective found by
$\chi^2_{\rm bf}$ and its residual by $\rfit=\sqrt{\chi^2_{\rm bf}}$.
The fits start from the injection, the linear shift and random offsets and are
continued with damped Gauss--Newton steps \cite{Marquardt1963} until the whitened
gradient $g_w$ falls below $0.01$ or the objective stops decreasing.
For smooth solutions we require no sampled nearby point lower by more than
$10^{-4}$ and a projected whitened gradient below $0.05$. Direct scans include
Hessian eigendirections and random directions (Appendix~\ref{app:fits}). These are operational local tests,
not certificates of a global minimum. We report solutions adjacent to a waveform
discontinuity, a jump of $\chi^2$ carried by the coprecessing $(2,\pm1)$
harmonic, separately as discontinuity-limited;
their scan outcome does not establish stationarity.

For a true global minimum $\chi_*^2$, the profile objective of an intrinsic
quantity $X$ obeys
\begin{equation}
 \begin{split}
 \Delta\chi^2_X(X_{\rm true})
 &=\min_{X(\bm\vartheta)=X_{\rm true}}\chi^2-\chi_*^2\\
 &\leq(\rinj)^2-\chi_*^2\equiv B_*^2\leq(\rinj)^2.
 \end{split}
 \label{eq:bound}
\end{equation}
The extrinsically optimized injected template is feasible under the constraint.
This supplies an exact objective bound without a waveform linearization
\cite{Lindblom2008}; converting it to a Gaussian significance needs additional
statistical assumptions. The numerical diagnostic
$B_{\rm cand}^2=(\rinj)^2-\chi_{\rm bf}^2$ obeys
$B_{\rm cand}^2\leq B_*^2$ and is therefore not a certified upper bound.
We tabulate it only as a candidate diagnostic; $\rinj$ supplies the conservative
bound independent of optimization success.

We call a fit with a Fisher-normalized displacement above unity and $\rfit<1$
a \emph{candidate} stealth bias \cite{VallisneriYunes2013}.
Establishing the significance of such a bias requires a profile likelihood or posterior
interval. The available environmental template improves the log likelihood over
the available vacuum fit by $\chi^2_{\rm bf}/2$ in zero noise; the improvement
relative to the globally best vacuum fit cannot exceed this value.

\section{Results}
\label{sec:results}

\subsection{Residual before intrinsic refitting}
\label{sec:detect}

\begin{figure*}[tbp]
 \centering
 \includegraphics[width=\textwidth]{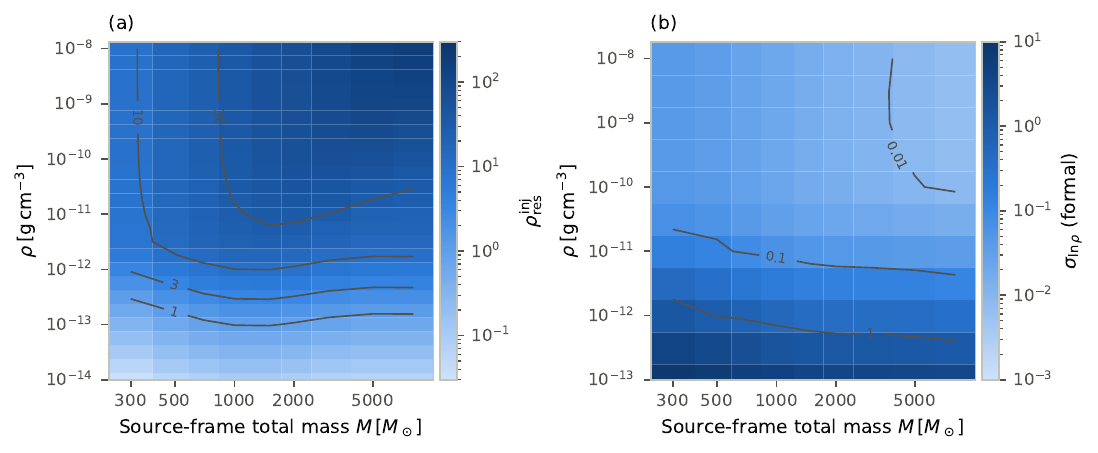}
 \caption{\label{fig:maps}
 (a) Residual $\rinj$ of the injected vacuum template after maximization over time,
 phase, and amplitude.  By Eq.~\eqref{eq:bound} its square bounds the profile-objective difference at the true value of every intrinsic parameter.  (b) Formal marginalized
 Fisher uncertainty $\sigma_{\ln\rho}$ of the density.}
\end{figure*}

The extrinsically aligned residual reaches unity
at $\rho\simeq(1.0\text{--}2.9)\times10^{-13}\,\gcc$ and three at
$(2.9\text{--}9.0)\times10^{-13}\,\gcc$ [Fig.~\ref{fig:maps}(a)].  At $10^{-12}\,\gcc$ it is $3.3\text{--}10.1$, largest at
$M=1500\,\Msun$: the starting phase is nearly independent of mass, apart from its logarithmic factor, but
heavier systems are louder while lighter ones place their early cycles, where the
phase is largest, closer to the minimum of the LISA noise.  At $10^{-8}\,\gcc$ the
residual approaches the network SNR (ratio $0.79\text{--}1.00$).  The
subdominant $|m'|=3$ track carries $1.0\text{--}3.0\%$ of the SNR,
so replacing the mode-resolved phase by the common carrier changes the residual by
at most $0.8\%$ up to $10^{-11}\,\gcc$.

\subsection{Measuring the density}
\label{sec:density}

When the phase is modeled, the formal uncertainty of $\ln\rho$, marginalized over
the eleven vacuum parameters with the regularizers of Eq.~\eqref{eq:priors}, is
$\sigma_{\ln\rho}=0.34\text{--}1.36$ at $10^{-12}\,\gcc$, a factor $1.40\text{--}3.90$ in $\rho$, and it decreases monotonically with mass
[Fig.~\ref{fig:maps}(b) and Table~\ref{tab:density}].  At
$1000\,\Msun$ it is $0.51$ (a factor $1.66$ in $\rho$), of the same order as the $\mathcal O(100\%)$ found
for aligned spins in Ref.~\cite{DuttaRoy2025}.  The conditional uncertainty scales as
$\rho^{-1}$, so at $10^{-13}\,\gcc$ the marginalized value ($3.2\text{--}8.1$) is limited by
the regularizer.  Above $3\times10^{-10}\,\gcc$ the marginalized value levels off at $0.007\text{--}0.044$:
once the environmental phase dominates the mass-ratio dependence of the waveform,
$\partial h/\partial\ln q$ becomes nearly parallel to $\partial h/\partial\ln\rho$
(correlation $\geq0.999$ in magnitude for $\rho\geq10^{-9}\,\gcc$) and the vacuum
information on $q$ sets the marginalized uncertainty.  At $10^{-12}\,\gcc$ the
density correlates with $\ln\Mc$ ($-0.84\text{ to }-0.65$) and $\chip$ ($0.22\text{--}0.65$) but hardly
with $\chieff$ ($-0.03\text{ to }0.20$); the correlation with $\chieff$ grows to
$0.63\text{--}0.88$ at $10^{-8}\,\gcc$.  The common carrier changes $\sigma_{\ln\rho}$ at
$10^{-12}\,\gcc$ by at most $13\%$.

\input{tables/density_precision.tex}

\begin{figure}[tbp]
 \centering
 \includegraphics[width=\columnwidth]{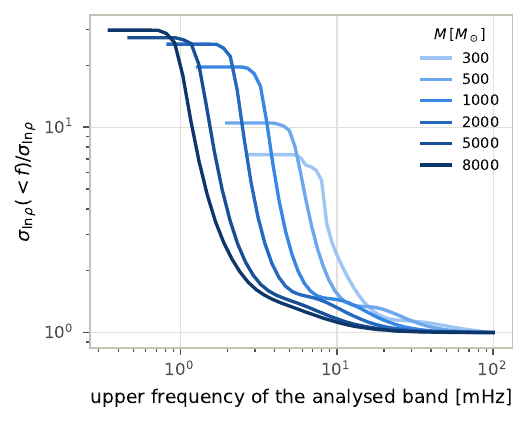}
 \caption{\label{fig:information}
 Marginalized $\sigma_{\ln\rho}$ at $\rho=10^{-12}\,\gcc$ when the analysis band is
 truncated at an upper frequency, relative to the full-band value.}
\end{figure}

The mass dependence does not come from the size of the phase, which is nearly independent of
mass apart from its logarithmic factor.  The information on $\ln\rho$ comes from the earliest cycles, where
$f^{-16/3}$ is largest: more than $99\%$ of the unmarginalized information lies below $2f_{\rm low}$ at every mass.  The conditional uncertainty is smallest at $M=1000\,\Msun$ ($0.078$), whose early cycles sit near the minimum of the noise.  It grows to $0.154$ at $8000\,\Msun$, whose start frequency lies where acceleration noise and the Galactic foreground raise $S_n$.  The SNR, in contrast,
accumulates at higher frequency, where it constrains the vacuum parameters that
correlate with $\ln\rho$; the fraction of $\rho_{\rm net}^2$ below $2f_{\rm low}$ falls
from $70\%$ at $300\,\Msun$ to $1\%$ at $8000\,\Msun$, and
truncating the band at $2f_{\rm low}$ inflates the marginalized $\sigma_{\ln\rho}$ by
$2.1$ at $300\,\Msun$ and $6.1$ at $8000\,\Msun$
(Fig.~\ref{fig:information}).  The marginalized precision therefore follows the
loudness of the source, from $\rho_{\rm net}=9$ at $300\,\Msun$ to
$218$ at $8000\,\Msun$.  These are local forecasts: the one-sigma
linear-signal test of the environmental Fisher matrices fails (remainders up to
$127$; Appendix~\ref{app:lsa}), and the conditional values
$\sigma^{\rm cond}_{\ln\rho}=0.078\text{--}0.194$ bound them from below.

\subsection{Biases from an unmodeled environment}
\label{sec:bias}

\begin{figure*}[tbp]
 \centering
 \includegraphics[width=\textwidth]{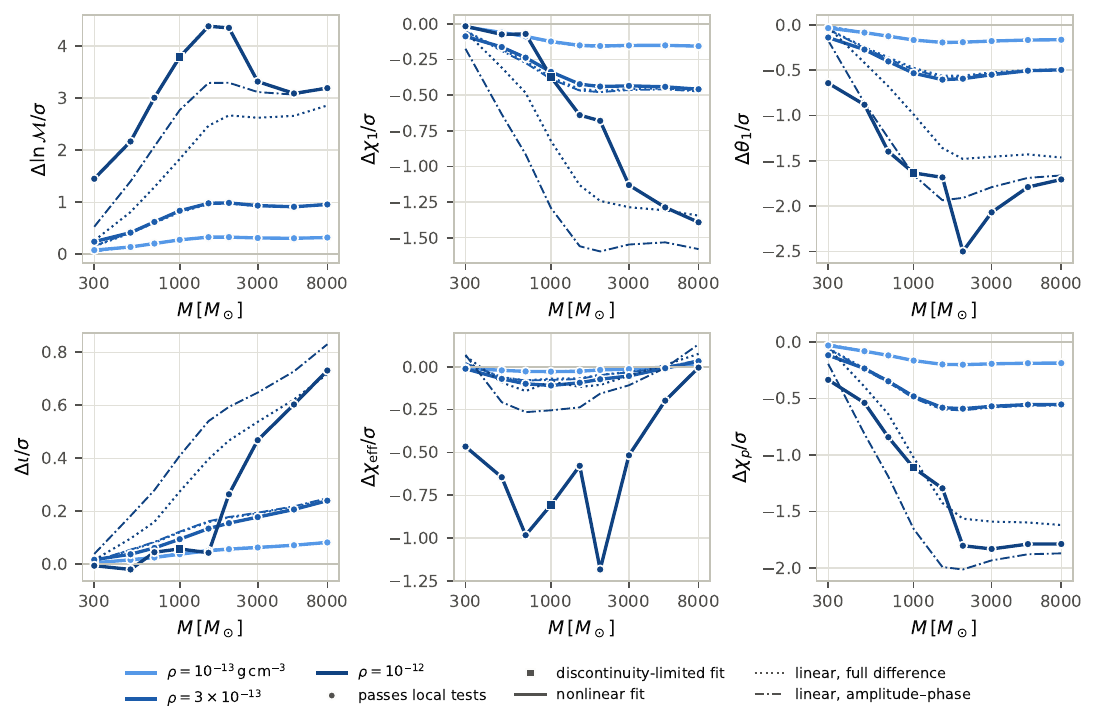}
 \caption{\label{fig:shifts}
 Normalized shifts $\Delta X/\sigma_X$ of $\ln\Mc$, $\chi_1$, $\theta_1$, $\iota$,
 $\chieff$, and $\chip$ caused by the unmodeled dynamical friction phase, from the
 nonlinear vacuum fits (solid lines and markers) and the linear projections,
 Eq.~\eqref{eq:cv} (full difference, dotted) and Eq.~\eqref{eq:cvap}
 (amplitude--phase, dash-dotted), with $\sigma_X$ the maximum-likelihood Fisher
 uncertainty at the injection.  The secondary spin is shown in
 Fig.~\ref{fig:secondary}.}
\end{figure*}

We fit the vacuum model to the environmental signal; Fig.~\ref{fig:shifts} and
Table~\ref{tab:shifts} give the resulting parameter displacements.
Of 27 fits through $10^{-12}\,\gcc$, 24 pass the smooth interior tests with
$g_w\leq0.015$, two pass projected tests at the cap $\chi_2=0.99$
($300$ and $700\,\Msun$), and one is discontinuity-limited
($1000\,\Msun$). No sampled point in the stated scans improves their objective by more than $10^{-4}$.

\emph{Linear versus nonlinear shifts.}  Both linear projections are accurate while the environmental residual is small: the largest difference $\delta_{\max}$ between linear and fitted normalized shifts, over the numerically differentiated parameters and derived spins, is $0.001$--$0.026$ at $10^{-13}\,\gcc$ and $0.007$--$0.093$ at $3\times10^{-13}\,\gcc$ for Eq.~\eqref{eq:cv} ($0.002$--$0.025$ and $0.015$--$0.089$ for Eq.~\eqref{eq:cvap}), and at these densities the two forms differ from each other by at most $0.03$.  At $10^{-12}\,\gcc$, where $\rinj=3.3\text{--}10.1$, $\delta_{\max}$ rises to $0.33$--$2.19$ for Eq.~\eqref{eq:cv} and $0.19$--$1.86$ for Eq.~\eqref{eq:cvap} (Table~\ref{tab:shifts}).  The amplitude--phase form has the smaller $\delta_{\max}$ at every mass and is closer to the fit in 85 of the 126 parameter entries, including every mass for $\ln\Mc$, $\ln q$, $\theta_1$, $\theta_2$, $\chi_{1z}$, and $\chi_{2z}$.  In contrast, $\chi_1$ and $\iota$ favor the full-difference form at every mass.  At $5000$ and $8000\,\Msun$ the amplitude--phase form reproduces the fitted chirp-mass shift to about $0.02$, whereas the full-difference form falls short by $0.43$ and $0.33$ (Fig.~\ref{fig:shifts}).  Below $3000\,\Msun$ neither form locates the fitted solution ($\delta_{\max}=0.92$--$1.86$ for the amplitude--phase and $1.19$--$2.19$ for the full-difference form).  Beyond $10^{-12}\,\gcc$ both linear shifts leave the search domain of the fits, first at $3\times10^{-12}\,\gcc$ (Appendix~\ref{app:lsa}).  The shifts below are those of the available nonlinear fits.

\emph{Size of the shifts.}  At $10^{-13}\,\gcc$ every normalized shift is below $0.33$ and $\rfit=0.05\text{--}0.30$.  At $3\times10^{-13}\,\gcc$ the chirp mass shifts by up to $0.99\sigma$ (at $M=2000\,\Msun$), the largest spin or orientation shift is $0.61\sigma$ (in $\theta_1$), $\chieff$ moves by at most $0.11\sigma$, and the residuals stay below $0.91$.  At $10^{-12}\,\gcc$ the response is no longer linear in density: relative to $3\times10^{-13}\,\gcc$, where a linear response would give $10/3$, the chirp-mass shifts grow by factors of $3.3$--$6.0$ and the $\chip$ shifts by $2.2$--$3.2$.  For $300$ and $500\,\Msun$ the fit leaves $\rfit=0.47$--$0.90$ and shifts the chirp mass by up to $2.17\sigma$, with the largest spin or orientation shift $1.05\sigma$ (in $\theta_2$).  For $M\geq700\,\Msun$ the fits shift $\ln\Mc$ by $3.0$--$4.4\sigma$ and leave $\rfit=1.28$--$3.00$, while $|\Delta\chieff|/\sigma_{\chieff}\leq1.18$; the largest shifts in $\ln q$, $\theta_1$, $\theta_2$, $\chi_1$, and $\chip$ are $2.8\sigma$, $2.5\sigma$, $3.0\sigma$, $1.4\sigma$, and $1.8\sigma$ (Table~\ref{tab:shifts}).  At $300$ and $700\,\Msun$ the fit drives the secondary spin to the boundary $\chi_2=0.99$ of the domain.  Every solution stays on the primary branch of $\chip$ (smallest branch margin $0.17$).

\subsection{Matched spin and harmonic controls}
\label{sec:matched}

To isolate waveform information from loudness, we compare four configurations at
$M=1000$ and $5000\,\Msun$. All use the same \texttt{IMRPhenomXPHM} implementation,
masses, redshift, inclination, reference frequency and frozen four-year window.
The aligned control removes the in-plane spins while preserving
$\chi_{1z}=0.8\cos1$ and $\chi_{2z}=0.6\cos2$; thus both component aligned spins
and $\chieff$ match the precessing injection. Its two spin magnitudes are
$|\chi_{1z}|$ and $|\chi_{2z}|$, with tilts $0$ and $\pi$.
The aligned analysis omits the three spin-orientation parameters, giving eight
vacuum parameters; the precessing analysis retains eleven. The quadrupole control
retains the coprecessing $(2,\pm2)$ pair and, for precessing spins, its full
precessional rotation, rather than the inertial $(2,\pm2)$ pair.

At the common distance of $3\,$Gpc, the four SNRs differ by less than
$1.4\%$. For the equal-SNR comparison in Table~\ref{tab:matched},
we rescale each signal to the SNR of the precessing case with higher harmonics at the same
mass, multiplying its data Fisher matrix and bias-driving vector by the squared
amplitude factor before adding the unchanged priors. The common SNRs are
$36.58$ and $147.70$, respectively. The projections use the full-difference form,
which agrees with the amplitude--phase form to within $0.03$ Fisher units in the
intrinsic parameters and derived spins at
$3\times10^{-13}\,\gcc$ on the main grid (Sec.~\ref{sec:bias}).

At equal SNR, the precessing configurations with higher harmonics improve the formal
marginalized density precision relative to their aligned counterparts by factors
$1.61$ and $1.53$, and the vacuum $\chieff$ precision by factors $3.5$ and $8.0$,
so the density gain survives a loudness match. The local projections show an
additional in-plane-spin response in the precessing cases, which the aligned
parameter space cannot represent. Higher harmonics reduce $\sigma_{\ln\rho}$ by
$0.15\%$ and $6.1\%$ in the aligned cases and by less than $0.37\%$ in the
precessing cases. The precession contrast and the aligned $5000\,\Msun$ harmonic
contrast are better resolved than the sub-percent harmonic gains, which should
not be overinterpreted given the numerical and waveform-approximation
uncertainties. This hierarchy holds for these two matched configurations and
their different active spin parameter spaces; it is not a population statement
or a test of fitting a precessing signal with an aligned model.

Changing all numerical derivative steps by factors $0.3$ and $3$ and halving the
frequency spacing changes the tabulated uncertainties by at most
$0.46\%$ and the tabulated spin projections by at most $0.006$ Fisher units.
This frequency-grid test does not resolve the signs of the near-zero $\chieff$
projections at $5000\,\Msun$.
Halving and doubling the Gaussian prior widths leaves the aligned-to-precessing
density-uncertainty ratio in the range
$1.43$--$1.64$ over the two masses.

\input{tables/shifts.tex}
\input{tables/matched_controls.tex}

\subsection{How the phase is absorbed}
\label{sec:mechanism}

The dynamical friction phase has no precessional structure of its own; the fit
absorbs it along the directions of the vacuum model that best mimic an extra
$f^{-16/3}$ phase over the band.  At $3\times10^{-13}\,\gcc$, where the linear and nonlinear shifts agree, the largest normalized shifts are $\ln\Mc$ ($0.99$), $\theta_1$ ($0.61$), $\chip$ ($0.59$), $\chi_1$ ($0.46$), $\ln q$ ($0.41$), $\theta_2$ ($0.32$).  The spin part has two components.  The fit reduces the primary in-plane spin ($\Delta\chi_{1\perp}/\sigma$ down to $-0.59$, equal to the $\chip$ shift because the primary sets $\chip$), and it moves aligned spin from the secondary to the primary along $m_1\Delta\chi_{1z}+m_2\Delta\chi_{2z}\simeq0$ ($\Delta\chi_{1z}/\sigma$ up to $+0.34$, $\Delta\chi_{2z}/\sigma$ down to $-0.31$), which leaves $\chieff$ nearly unchanged; together they lower $\chi_1$ and $\theta_1$.  The same two components carry the shifts at $10^{-12}\,\gcc$ ($\Delta\chi_{1\perp}/\sigma$ down to $-1.83$, $\Delta\chi_{1z}/\sigma$ up to $+1.92$, $\Delta\chi_{2z}/\sigma$ down to $-1.91$), where $\chieff$ moves by at most $1.18\sigma$.  Both directions are weakly
constrained, whereas $\sigma_{\chieff}$ is $8$--$10$ times smaller than
$\sigma_{\chi_{1z}}$ and $13$--$17$ times smaller than $\sigma_{\chip}$: the phase is
absorbed where the vacuum model is soft, and the tightly measured aligned-spin
combination moves least in absolute terms.  This ordering is specific to the injection studied,
in which the primary in-plane spin sets $\chip$, and $\chieff$ is not protected in
general: its correlation with $\ln\rho$ grows with density.

\subsection{Bias versus distinguishability}
\label{sec:stealth}

\begin{figure}[tbp]
 \centering
 \includegraphics[width=\columnwidth]{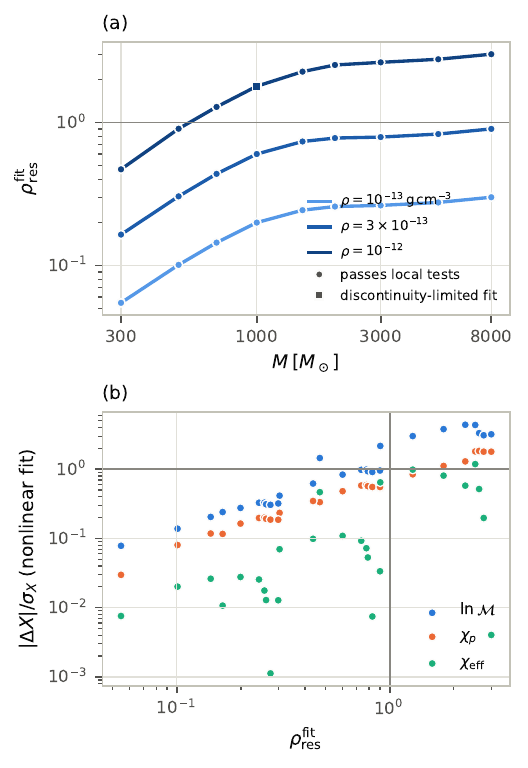}
 \caption{\label{fig:stealth}
 (a) Residual $\rfit$ after the nonlinear vacuum fit. Round markers: fits that pass the local tests of Sec.~\ref{sec:fits} (no sampled nearby point lower by more than $10^{-4}$ and $g_w<0.05$; at $300$ and $700\,\Msun$
 with $\chi_2$ held at the $0.99$ cap); square: discontinuity-limited fit.  (b) Fitted normalized shifts
 of $\ln\Mc$, $\chip$, and $\chieff$ at every grid point up to $10^{-12}\,\gcc$ versus
 $\rfit$; the upper left quadrant contains candidate stealth biases under the Fisher normalization.}
\end{figure}

Figure~\ref{fig:stealth} relates the fitted displacements to the residuals left
by the available vacuum fits. At $(300\,\Msun,10^{-12}\,\gcc)$ and
$(500\,\Msun,10^{-12}\,\gcc)$, chirp-mass displacements of $1.45$ and $2.17$
Fisher units coexist with $\rfit=0.47$ and $0.90$; these displaced fits are the
candidate stealth biases. For $M\geq700\,\Msun$ at the same density, fitted residuals
$1.3$--$3.0$ correspond to available-template log-likelihood differences
$0.8$--$4.5$. At the three denser points, the lowest residuals found are
$7.1$--$35.1$ (Table~\ref{tab:recoveries}), which suggests distinguishability within this waveform
prescription; these residuals are upper bounds on the attainable minimum, and
one of them comes from an unconverged fit at $(5000\,\Msun,10^{-10}\,\gcc)$.

\input{tables/recoveries.tex}

\section{Discussion and conclusions}
\label{sec:discussion}

Three questions organize the results: whether the environment can be distinguished
from the best vacuum fit, whether the vacuum parameters are displaced significantly,
and whether the data could attribute a displacement to gas. The residual left by
the nonlinear fits addresses the first question, the fitted shifts quantify the
second, and the likelihood gain of the environmental template bounds the evidence
available for the third.

A generic-spin template absorbs part of the phase where its parameter space is
soft. For the fiducial injection the spin shift combines a smaller in-plane spin of
the primary with a larger aligned spin on the primary and a smaller one on the
secondary, in proportions that nearly preserve $\chieff$, whose absolute shift never
exceeds $0.027$ and whose normalized shift stays below that of the primary tilt. An
aligned-spin template lacks the in-plane direction, and together the two components
lower the primary spin magnitude and tilt, which are among the quantities used to
infer formation channels. The ordering is specific to the injected geometry,
in which the primary in-plane spin sets $\chip$, and it does not protect $\chieff$
in general.

A small residual does not imply accurate parameters. At $10^{-12}\,\gcc$ the fits to
the two lightest binaries leave residuals of $0.47$ and $0.90$ while displacing the
chirp mass by $1.45$ and $2.17$ Fisher units, so the vacuum model reproduces the
signal to within the noise although the masses and spins have moved. For the heavier
binaries the residuals rise to $1.3$--$3.0$ and the chirp-mass shift reaches $4.4$
units. Up to $3\times10^{-13}\,\gcc$ the residuals stay below $0.91$ and every shift
is below one unit, whereas the lowest residuals at the three denser points,
$7.1$--$35.1$, suggest distinguishability within this waveform prescription. The
onset of parameter displacement can therefore precede the onset of distinguishability,
and a test based only on the residual underestimates the effect of the gas. At
$1000\,\Msun$ the fitted $\Delta\ln\Mc=6.4\times10^{-6}$ and the density precision are
of the same order as aligned-spin forecasts~\cite{DuttaRoy2025}, while the precessing
template also moves the primary tilt and $\chip$ by $1.6\sigma$ and $1.1\sigma$.
The matched comparisons of Sec.~\ref{sec:matched} isolate this role of precession.

Linear projections agree with the fits to better than $0.1$ Fisher units up to
$3\times10^{-13}\,\gcc$. At $10^{-12}\,\gcc$, where the accumulated phase exceeds a
radian, linearizing the phase is better than
linearizing the strain at every mass and reproduces the chirp-mass shift at $5000$ and
$8000\,\Msun$, but below $3000\,\Msun$ it still misses the fitted shifts by up to
$1.9\sigma$ for this precessing configuration. The derivatives that enter the
projections are stable, since each harmonic track is differentiated before summing,
and this holds independently of the diagonal approximation of Eq.~\eqref{eq:inner}
(Appendix~\ref{app:numerics}). The mismatch therefore reflects the strongly
correlated, non-quadratic likelihood (Appendices~\ref{app:lsa} and~\ref{app:fits}),
which makes nonlinear fits necessary.

The Fisher-normalized displacements are not posterior biases of known significance.
The fits are zero-noise point estimates, the Fisher covariance fails the one-sigma
linear-signal test (Appendix~\ref{app:lsa}), and the searches establish only local
convergence under the $\chi_2=0.99$ cap and the waveform discontinuity of
Sec.~\ref{sec:fits}, with one fit unconverged. Their significance requires
posterior-level injection-recovery studies with noise realizations. Attributing a
displacement to gas further requires comparing the vacuum and environmental
hypotheses. In zero noise the environmental template improves the log likelihood
over the best vacuum fit by at most $\chi^2_{\rm bf}/2$, only about $0.1$ and $0.4$
for the two candidate stealth biases before any Occam penalty, and this comparison
also depends on the priors, the noise, the optimization and waveform uncertainties.
Our analysis therefore demonstrates a mechanism for environmental bias without
establishing its significance in realistic LISA observations.

These results also indicate when the data would favor a waveform that includes the
disk. The injected template already leaves a residual above unity at
$(1\text{--}3)\times10^{-13}\,\gcc$ (Sec.~\ref{sec:detect}), but refitting absorbs much
of the phase. On our grid the signal alone would favor the disk only marginally for
the heavier binaries at $10^{-12}\,\gcc$ and clearly only at higher densities; below
this level the imprint of the disk survives only in the displaced parameters. Even
an unabsorbed residual would not single out dynamical friction, because accretion,
migration torques and a line-of-sight acceleration also add dephasing at negative PN
order \cite{Toubiana2021,Garg2024Systematics,Copparoni2026}. The same degeneracy
affects tests of general relativity. Dipole radiation and other low-frequency
deviations from the theory also appear as dephasing at negative PN order
\cite{YunesPretorius2009}, so an unmodeled disk can be mistaken for such a deviation
\cite{Toubiana2021,Garg2024Systematics}. Modeling the environment is therefore
also needed before these sources can be used to test general relativity.

Multimessenger observations offer an independent route. Mergers in AGN disks can
produce electromagnetic emission through accretion onto the binary
\cite{Bartos2017,Caputo2020} or a flare from the kicked remnant moving through the
gas \cite{McKernan2019}, and such a flare has been proposed as a counterpart of
GW190521 \cite{Graham2020}. A multiyear LISA observation provides a sky position and
coalescence time before merger for targeted searches, although our sky-averaged
response does not quantify the localization. Identifying the host AGN would
establish the disk independently of the waveform and justify the environmental
template, and disk models fitted to the host \cite{SirkoGoodman2003,Thompson2005}
would provide a density prior that helps break its correlation with the masses and spins
(Sec.~\ref{sec:density}). Conversely, comparing the gravitational-wave density with
that expected from the host would test the dynamical friction prescription. For the
lightest binaries, which host the candidate stealth biases, the merger also falls in
the band of next-generation ground-based detectors \cite{Jani2020Multiband}, where
the gas phase is negligible, so a multiband observation would give an independent
vacuum measurement of the masses and spins.

When the phase is modeled, precession improves the formal density precision by
factors $1.61$ and $1.53$ relative to matched aligned-spin binaries at equal SNR and
tightens the $\chieff$ constraint, whereas higher harmonics change the density
precision by at most $6.1\%$. These forecasts constrain the wake-phase coefficient at
fixed sound speed. Adding $\ln c_s$ as a nuisance parameter with a unit-width
regularizer raises $\sigma_{\ln\rho}$ at $10^{-12}\,\gcc$ from $0.509$ to $0.528$ at
$1000\,\Msun$ and from $0.367$ to $0.399$ at $5000\,\Msun$, but this local test does not
show that the density can be recovered independently of the wake model, and the
matched controls do not calibrate posterior widths.

The environmental model contains only the leading dynamical friction phase and does
not evolve the MSA precession angles along the gas-modified trajectory. We omit
accretion~\cite{Caputo2020}, migration~\cite{Kocsis2011,Garg2022Gas},
acceleration~\cite{Tagawa2026Phase}, disk structure~\cite{SirkoGoodman2003,Thompson2005},
and eccentricity \cite{Toubiana2021,Sberna2022,Garg2024Systematics,Garg_2025}. The
fractional increase of $\dot f$ is small at $10^{-12}\,\gcc$ but reaches $0.49$ at
$10^{-8}\,\gcc$, where the leading prescription and the vacuum observation window are
extrapolated. For gas at rest in the binary frame the primary Mach number at the start
of the band is only $1.11$--$1.68$, close to the transonic regime where the supersonic
wake prescription needs scrutiny, and bulk flow or turbulence can change it. The
sky-averaged sensitivity omits the time-dependent response~\cite{Cutler1998}, which
can alter spin--inclination correlations. Natural extensions are a broader range of
source geometries, a self-consistent treatment of the orbital and precession
dynamics in gas, and a realistic detector response.

Neglecting the disk thus has two consequences for IMBH binaries in AGN disks. First,
a generic-spin vacuum template can take up enough of the dynamical friction phase to
displace the inferred source parameters while leaving a residual too small to be
distinguished from noise, so the absence of an environmental residual is not
evidence that the environment is unimportant. Second, the displaced parameters
include the primary in-plane spin and the aligned spins, which trace formation
channels, so neglecting the gas biases formation-channel inferences as well as the
masses. Generic-spin templates, nonlinear fits, and, where
available, electromagnetic or multiband information are needed to assess both
distinguishability and the accuracy of the inferred masses and spins.

\begin{acknowledgments}
The authors thank colleagues at the Relativity and Cosmology Research Centre for
useful discussions.  B.S. acknowledges support from the Department of Science and
Technology (DST), Government of India, through the DST--ANRF SURE (SERB) research
grant, File No.~ANRF/SUR/2022/001497.  Waveforms were generated with LALSuite
\cite{LALSuite} (LAL 7.7.1, LALSimulation 6.2.1).  The authors used Claude
(Opus 5.5, Anthropic) to assist with language editing and improving the overall
clarity of the manuscript. The authors directed the editing process, reviewed and
verified the resulting text, and take full responsibility for the scientific content.
\end{acknowledgments}

\section*{Data availability}

The analysis codes along with the notebook are available from the corresponding author on reasonable request.

\appendix

\section{Harmonic tracks and numerical convergence}
\label{app:numerics}

\emph{Derivatives.}  Differencing the complex four-year strain fails for the chirp
mass, because a small perturbation moves the accumulated phase by many radians. For
each track and polarization we therefore difference the logarithmic amplitude and the
unwrapped relative phase, $\partial\tilde h=\tilde h\,[\partial\ln|\tilde h|+\ii\,\partial\arg\tilde h]$,
with five-point stencils; each track has a single smooth phase and unwraps cleanly.
Steps are scanned one parameter at a time, and we adopt the center of the widest
plateau on which all marginalized uncertainties agree to $1\%$ and all normalized
shifts to $0.02+1\%$ ($3\times10^{-7}$--$10^{-4}$ in $\ln\Mc$ and
$10^{-5}$--$3\times10^{-4}$ in the other intrinsic parameters).  Replacing every
adopted step by its neighbor changes no normalized linear shift up to
$10^{-12}\,\gcc$ by more than $0.007$, and the derivatives agree with complex central
differences at very small steps to $3\times10^{-5}$ ($1.8\times10^{-3}$ for
$\phi_{12}$ at $1000\,\Msun$).

\begin{figure*}[tbp]
 \centering
 \includegraphics[width=\textwidth]{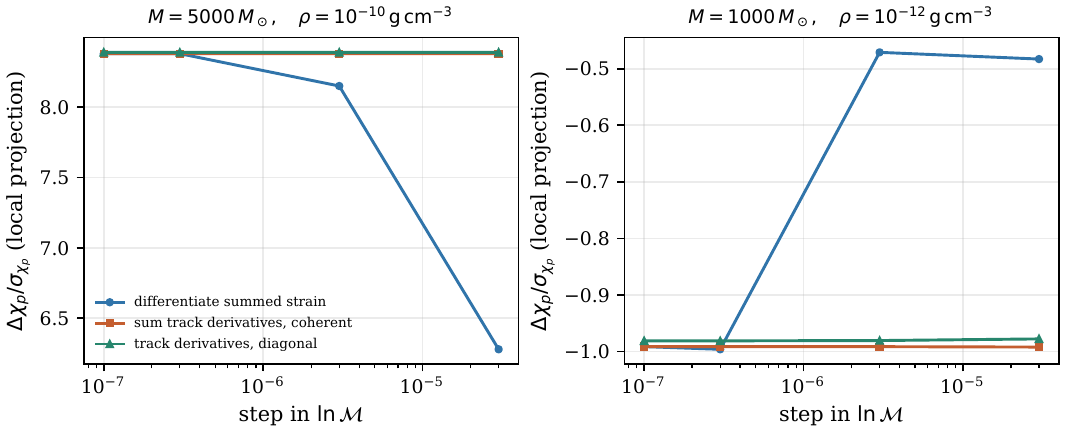}
 \caption{\label{fig:convergence}
 Normalized local projection of $\chip$ versus the log-chirp-mass derivative step on a
 common band, for the summed strain, per-track derivatives with coherent products, and
 the diagonal-track likelihood.  Left: $(5000\,\Msun,10^{-10}\,\gcc)$; right:
 $(1000\,\Msun,10^{-12}\,\gcc)$.}
\end{figure*}

\emph{Harmonic interference.}  Differentiating the summed strain produces spurious
large-step plateaus in the normalized $\chip$ projection, whereas summing per-track
derivatives gives step-independent values (Fig.~\ref{fig:convergence}). Keeping or
dropping the cross-track products then changes the result by about $1\%$ at
$1000\,\Msun$, a difference that changes sign as $\Delta f$ is refined and is
therefore aliasing of the undersampled cross-track oscillations. Evaluating the
omitted cross-track integrals with randomized (scrambled Sobol) quadrature at $1000$ and
$5000\,\Msun$ and $10^{-12}\,\gcc$ changes $\sigma_{\chip}$, $\sigma_{\ln\rho}$ and the
fit residual by less than $0.014\%$, and the normalized $\chip$ projection by at most
$0.0005$.

\emph{Frequency resolution.}  Halving and quartering $\Delta f$ changes the
track-resolved normalized shifts by at most $0.14$ ($0.006$ between the two finest
grids) and the marginalized uncertainties by at most $0.30\%$, against up to $0.59$
for the summed-strain calculation.

\section{Validity of the linear approximations}
\label{app:lsa}

The Fisher covariance and Eq.~\eqref{eq:cv} rely on the linear-signal approximation
\cite{Vallisneri2008}.  At the one-sigma surface of the vacuum Fisher matrix, along
the principal axes of the correlation matrix, the noise-weighted remainder
$\|h(\bm\vartheta+\bm v)-h(\bm\vartheta)-J\bm v\|$ exceeds unity along $5$--$7$ of the
eleven axes, with maxima of $13$--$124$ ($127$ for the environmental matrices), mostly
along soft axes that mix the spins and $\phi_{12}$ with $\ln q$, $t_c$, $\phi_c$ and the
inclination--distance pair.  The marginalized uncertainties therefore rest on
cancellations along a curved degeneracy valley that the linear expansion follows only
locally.  Over the Fisher grid the full-difference and amplitude--phase shifts leave
the search domain of the fits at $16$ and $65$ of $99$ points, first at
$3\times10^{-12}\,\gcc$.  Conversely, at the two lowest fitted densities the
normalized shifts are accurate ($\delta_{\max}<0.1$; Table~\ref{tab:shifts}), although
at most masses the template at the linear shift leaves a larger re-maximized residual
than the injected template: along the stiffest combinations, a displacement negligible
compared with any marginalized uncertainty still changes the waveform by many noise units.

\section{Nonlinear fits}
\label{app:fits}

\begin{figure*}[tbp]
 \centering
 \includegraphics[width=\textwidth]{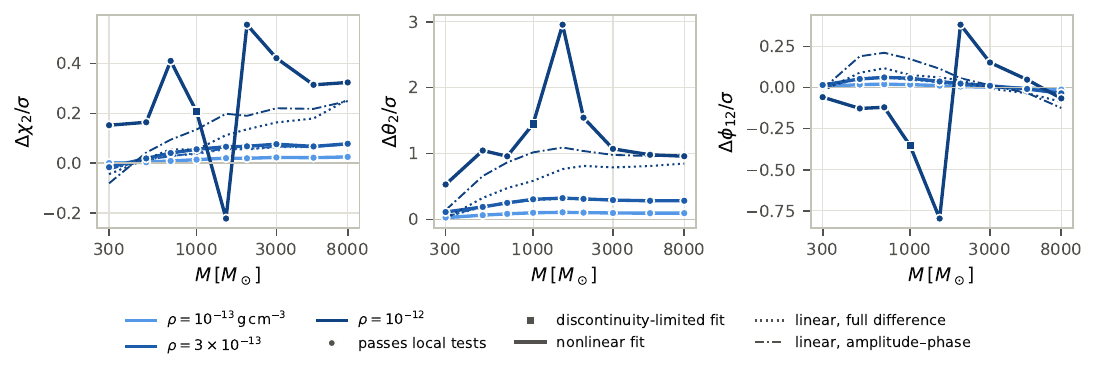}
 \caption{\label{fig:secondary}
 As Fig.~\ref{fig:shifts} for $\chi_2$, $\theta_2$, and $\phi_{12}$.}
\end{figure*}

\emph{Procedure.}  The initial searches combined damped Gauss--Newton
\cite{Marquardt1963}, Fisher-whitened L-BFGS and derivative-free polishing.  They ran
with a fixed iteration budget, ending with $g_w$ up to $0.52$ at $10^{-12}\,\gcc$, so
each was continued from the lowest $\chi^2$ reached by any start, under Marquardt
damping, until $g_w<0.01$ and the decrease of $\chi^2$ stalled.  Each end point was then
probed with a central-difference Hessian and with direct evaluations of $\chi^2$ at
whitened distances $0.01$--$0.3$ along every Hessian eigenvector and $20$ random
directions, restarting from any point lower by more than $10^{-4}$.  The surfaces are
strongly non-quadratic: along the stiff valley directions $\chi^2$ grows as the fourth
power of the displacement.  The continuation lowered $\chi^2$ by up to $0.42$ and
changed the normalized shifts by up to $1.12\sigma$ (in $\ln q$ at
$(2000\,\Msun,10^{-12}\,\gcc)$).

\emph{Outcome.}  Of the 27 continued fits up to $10^{-12}\,\gcc$, 24 pass the local
tests with $g_w\leq0.015$; two lie on the $\chi_2=0.99$ boundary (300 and
$700\,\Msun$ at $10^{-12}\,\gcc$), where raising $\chi_2$ above the cap by up to $0.005$
lowers $\chi^2$ by at most $1.6\times10^{-6}$; and one, at
$(1000\,\Msun,10^{-12}\,\gcc)$, is discontinuity-limited.  The waveform discontinuities
met at $300$, $500$, $700$ and $1000\,\Msun$ ($10^{-12}\,\gcc$) are jumps of
$\Delta\chi^2=0.004$, $0.014$, $0.034$ and $0.068$ within a whitened distance far below
$0.01$, carried by the $|m'|=1$ track; each fit was continued from the far side and the
lower minimum kept.  The gradient statistic depends on the derivative scale
($g_w=0.015$--$0.127$ at $(1500\,\Msun,10^{-12}\,\gcc)$), so these tests are operational,
not certificates.  Re-evaluating the 30 saved fits reproduces their objectives to
$2.1\times10^{-7}$, and refining $\Delta f$ to $5\times10^{-7}\,$Hz at fixed parameters
changes the residual SNR by at most $1.14\%$.  Prior-regularized fits at the five
multi-start points differ from the maximum-likelihood fits by up to $0.313$ Fisher
units at $10^{-12}\,\gcc$, so prior insensitivity of the shifts is not established.

\emph{Dense points.}  At $3\times10^{-12}$ and $10^{-10}\,\gcc$ the multi-start fits
end in distinct valleys whose parameters differ by $1.2$--$31\sigma$.  The continued
residuals are $7.06$ (discontinuity-limited), $7.59$ and $35.12$ (not converged, on
the $\chi_2$ boundary; an upper bound on the local minimum).  No start finds a residual
below unity, which does not exclude unvisited vacuum solutions.

\emph{Secondary spin.}  The fitted shifts of $\chi_2$, $\theta_2$ and $\phi_{12}$
(Fig.~\ref{fig:secondary}) stay below $0.33\sigma$ at $3\times10^{-13}\,\gcc$; at
$10^{-12}\,\gcc$, $\theta_2$ shifts by $0.5$--$3.0\sigma$, $\chi_2$ by at most
$0.6\sigma$, and $\phi_{12}$ by at most $0.8\sigma$.

\bibliography{references}

\end{document}

%% file: tables/setup.tex
\begin{table}[t]
\caption{\label{tab:setup}Fiducial binary parameters and analysis configuration.  Masses
are source-frame quantities.  Spin angles and the inclination are specified at
$f_{\rm ref}=10^{-2}\,\mathrm{Hz}$.}
\begin{ruledtabular}
\begin{tabular}{lc}
Quantity & Value\\
\hline
$q=m_1/m_2$ & $2$\\
Redshift $z$ & $0.5$\\
Luminosity distance $D_L$ & $3\,\mathrm{Gpc}$\\
$\chi_1,\chi_2$ & $0.8,\;0.6$\\
$\theta_1,\theta_2$ & $1.0,\;2.0\,\mathrm{rad}$\\
$\phi_{12}$ & $1.5\,\mathrm{rad}$\\
Inclination $\iota$ & $0.8\,\mathrm{rad}$\\
$\chi_{\rm eff},\chi_p$ & $0.205,\;0.673$\\
Waveform & \texttt{IMRPhenomXPHM}, MSA-223\\
Harmonic tracks $|m'|$ & $1,2,3,4$\\
Observation time & $4\,\mathrm{yr}$ (track $m'$ from $m'f_{\rm low}/2$)\\
$f_{\max}$; $\Delta f$ & $0.1\,\mathrm{Hz}$; $2\times10^{-6}\,\mathrm{Hz}$\\
Sound speed $c_s/c$ & $10^{-2}$\\
Mass grid & $300$--$8000\,M_\odot$ (9 values)\\
Density, morphology & $10^{-14}$--$10^{-8}\,\mathrm{g\,cm^{-3}}$ (25 values)\\
Density, Fisher and shifts & $10^{-13}$--$10^{-8}\,\mathrm{g\,cm^{-3}}$ (11 values)\\
\end{tabular}
\end{ruledtabular}
\end{table}

%% file: tables/density_precision.tex
\begin{table}[tbp]
\caption{\label{tab:density}Formal density precision at
$\rho=10^{-12}\,\mathrm{g\,cm^{-3}}$ (regularizers of Eq.~\eqref{eq:priors}
included): four-year start frequency $f_{\rm low}$,
network signal-to-noise ratio, marginalized $\sigma_{\ln\rho}$ and the factor
$e^{\sigma_{\ln\rho}}$, the same for the common-carrier phase
($\sigma^{\rm cc}_{\ln\rho}$), the conditional value
$\sigma^{\rm cond}_{\ln\rho}=\Gamma_{\ln\rho\ln\rho}^{-1/2}$, and the correlation
coefficients of $\ln\rho$ with $\ln\mathcal M$ and $\chi_p$.}
\begin{ruledtabular}
\begin{tabular}{ccccccccc}
$M$ & $f_{\rm low}$ & $\rho_{\rm net}$ & $\sigma_{\ln\rho}$ & $e^{\sigma_{\ln\rho}}$ &
$\sigma^{\rm cc}_{\ln\rho}$ & $\sigma^{\rm cond}_{\ln\rho}$ & $c_{\ln\rho,\ln\mathcal M}$ & $c_{\ln\rho,\chi_p}$\\
$[M_\odot]$ & [mHz] & & & & & & & \\
\hline
300 & 5.34 & 9.0 & 1.36 & 3.90 & 1.20 & 0.194 & -0.65 & +0.22\\
500 & 3.88 & 17.1 & 0.95 & 2.59 & 0.87 & 0.116 & -0.82 & +0.60\\
700 & 3.15 & 25.2 & 0.69 & 1.99 & 0.66 & 0.090 & -0.84 & +0.64\\
1000 & 2.52 & 36.6 & 0.51 & 1.66 & 0.50 & 0.078 & -0.83 & +0.65\\
1500 & 1.95 & 53.3 & 0.42 & 1.52 & 0.41 & 0.083 & -0.82 & +0.64\\
2000 & 1.63 & 68.4 & 0.39 & 1.48 & 0.39 & 0.098 & -0.80 & +0.62\\
3000 & 1.27 & 96.4 & 0.39 & 1.47 & 0.38 & 0.129 & -0.78 & +0.60\\
5000 & 0.92 & 147.7 & 0.37 & 1.44 & 0.36 & 0.154 & -0.76 & +0.57\\
8000 & 0.69 & 218.3 & 0.34 & 1.40 & 0.33 & 0.154 & -0.74 & +0.54\\
\end{tabular}
\end{ruledtabular}
\end{table}

%% file: tables/shifts.tex
\squeezetable
\begin{table*}[tbp]
\caption{\label{tab:shifts}Fitted parameter shifts caused by the unmodeled
dynamical-friction phase at $3\times10^{-13}$ and $10^{-12}\,\mathrm{g\,cm^{-3}}$ (at
$10^{-13}\,\mathrm{g\,cm^{-3}}$ every normalized shift is below $0.33$;
Sec.~\ref{sec:bias}).  $\rho_{\rm res}^{\rm inj}$: residual of the injected
vacuum template after extrinsic alignment; $\rho_{\rm res}^{\rm fit}$: residual
after the available nonlinear vacuum fit; $B_{\rm cand}$: candidate diagnostic defined below Eq.~\eqref{eq:bound}, not a certified bound;
$\delta_{\max}^{\rm FD}$ and $\delta_{\max}^{\rm AP}$: largest difference between the full-difference
[Eq.~\eqref{eq:cv}] or amplitude--phase [Eq.~\eqref{eq:cvap}] linear projection and the fitted
normalized shift, over the numerically differentiated parameters and the derived spins.
Shift columns give the fitted $\Delta X/\sigma_X$, with $\sigma_X$ the maximum-likelihood
Fisher uncertainty at the injection; both linear projections are plotted in
Figs.~\ref{fig:shifts} and~\ref{fig:secondary}. A double dagger marks discontinuity-limited fits (Sec.~\ref{sec:fits}).}
\begin{ruledtabular}
\begin{tabular}{cccccccccccccc}
$\rho\,[\mathrm{g\,cm^{-3}}]$ & $M\,[M_\odot]$ & $\rho_{\rm res}^{\rm inj}$ &
$\rho_{\rm res}^{\rm fit}$ & $B_{\rm cand}$ & $\delta_{\max}^{\rm FD}$ & $\delta_{\max}^{\rm AP}$ &
$\ln\mathcal M$ & $\ln q$ & $\chi_1$ & $\theta_1$ & $\theta_2$ & $\chi_{\rm eff}$ & $\chi_p$\\
\hline
$3\times10^{-13}$ & 300 & 1.03 & 0.16 & 1.02 & 0.09 & 0.09 & $+0.24$ & $+0.07$ & $-0.09$ & $-0.14$ & $+0.11$ & $-0.01$ & $-0.12$\\
$3\times10^{-13}$ & 500 & 1.83 & 0.30 & 1.81 & 0.03 & 0.03 & $+0.41$ & $+0.18$ & $-0.16$ & $-0.27$ & $+0.19$ & $-0.07$ & $-0.23$\\
$3\times10^{-13}$ & 700 & 2.49 & 0.44 & 2.45 & 0.04 & 0.04 & $+0.62$ & $+0.27$ & $-0.24$ & $-0.40$ & $+0.25$ & $-0.10$ & $-0.35$\\
$3\times10^{-13}$ & 1000 & 3.08 & 0.60 & 3.02 & 0.06 & 0.05 & $+0.83$ & $+0.36$ & $-0.34$ & $-0.54$ & $+0.31$ & $-0.11$ & $-0.48$\\
$3\times10^{-13}$ & 1500 & 3.13 & 0.73 & 3.05 & 0.04 & 0.04 & $+0.98$ & $+0.41$ & $-0.42$ & $-0.61$ & $+0.32$ & $-0.09$ & $-0.58$\\
$3\times10^{-13}$ & 2000 & 2.77 & 0.78 & 2.66 & 0.03 & 0.04 & $+0.99$ & $+0.41$ & $-0.44$ & $-0.60$ & $+0.31$ & $-0.07$ & $-0.59$\\
$3\times10^{-13}$ & 3000 & 2.22 & 0.79 & 2.08 & 0.02 & 0.03 & $+0.93$ & $+0.40$ & $-0.43$ & $-0.55$ & $+0.29$ & $-0.05$ & $-0.57$\\
$3\times10^{-13}$ & 5000 & 1.92 & 0.83 & 1.73 & 0.01 & 0.02 & $+0.91$ & $+0.38$ & $-0.44$ & $-0.51$ & $+0.28$ & $-0.01$ & $-0.55$\\
$3\times10^{-13}$ & 8000 & 1.93 & 0.90 & 1.71 & 0.01 & 0.02 & $+0.96$ & $+0.40$ & $-0.46$ & $-0.50$ & $+0.28$ & $+0.03$ & $-0.55$\\
\hline
$10^{-12}$ & 300 & 3.30 & 0.47 & 3.27 & 1.19 & 0.92 & $+1.45$ & $+0.94$ & $-0.02$ & $-0.64$ & $+0.53$ & $-0.47$ & $-0.33$\\
$10^{-12}$ & 500 & 5.89 & 0.90 & 5.82 & 1.36 & 0.96 & $+2.17$ & $+1.54$ & $-0.07$ & $-0.88$ & $+1.05$ & $-0.65$ & $-0.54$\\
$10^{-12}$ & 700 & 8.00 & 1.28 & 7.90 & 1.72 & 1.20 & $+3.01$ & $+2.05$ & $-0.07$ & $-1.40$ & $+0.96$ & $-0.98$ & $-0.84$\\
$10^{-12}$ & 1000$^{\ddagger}$ & 9.93 & 1.79 & 9.77 & 1.96 & 1.34 & $+3.79$ & $+2.44$ & $-0.37$ & $-1.63$ & $+1.45$ & $-0.81$ & $-1.11$\\
$10^{-12}$ & 1500 & 10.14 & 2.26 & 9.89 & 2.19 & 1.86 & $+4.38$ & $+2.75$ & $-0.64$ & $-1.68$ & $+2.96$ & $-0.58$ & $-1.30$\\
$10^{-12}$ & 2000 & 8.99 & 2.52 & 8.63 & 1.74 & 1.45 & $+4.35$ & $+2.76$ & $-0.68$ & $-2.50$ & $+1.54$ & $-1.18$ & $-1.80$\\
$10^{-12}$ & 3000 & 7.21 & 2.63 & 6.71 & 0.70 & 0.42 & $+3.32$ & $+1.69$ & $-1.13$ & $-2.07$ & $+1.07$ & $-0.52$ & $-1.83$\\
$10^{-12}$ & 5000 & 6.20 & 2.76 & 5.55 & 0.43 & 0.25 & $+3.09$ & $+1.42$ & $-1.29$ & $-1.79$ & $+0.98$ & $-0.20$ & $-1.79$\\
$10^{-12}$ & 8000 & 6.25 & 3.00 & 5.48 & 0.33 & 0.19 & $+3.19$ & $+1.42$ & $-1.39$ & $-1.71$ & $+0.96$ & $0.00$ & $-1.79$\\
\end{tabular}
\end{ruledtabular}
\end{table*}

%% file: tables/matched_controls.tex
\squeezetable
\begin{table}[tbp]
\setlength{\tabcolsep}{3pt}
\caption{\label{tab:matched}Matched waveform controls at equal SNR within each mass.
A and P denote aligned and precessing spins; 22 retains only the coprecessing
$(2,\pm2)$ modes, and HM retains all modes of Eq.~\eqref{eq:tracks}.
The aligned controls preserve both component aligned spins.
The density column is the formal marginalized forecast at $10^{-12}\,\gcc$;
$b_X\equiv\Delta X/\sigma_X$ is the full-waveform-difference projection at
$3\times10^{-13}\,\gcc$. All columns include the same regularizers on shared
parameters; $\chi_p$ is absent from the aligned parameter space.
These projections are local diagnostics, not new nonlinear recoveries.}
\begin{ruledtabular}
\begin{tabular}{cccccc}
$M/\Msun$ & Model & $\sigma_{\ln\rho}$ & $\sigma_{\chieff}$ & $b_{\chieff}$ & $b_{\chip}$\\
\hline
1000 & A22 & 0.822 & 0.0401 & -0.018 & -- \\
1000 & AHM & 0.821 & 0.0398 & -0.020 & -- \\
1000 & P22 & 0.510 & 0.0112 & -0.063 & -0.484 \\
1000 & PHM & 0.509 & 0.0112 & -0.063 & -0.482 \\
5000 & A22 & 0.598 & 0.0285 & -0.280 & -- \\
5000 & AHM & 0.561 & 0.0226 & -0.226 & -- \\
5000 & P22 & 0.368 & 0.0028 & -0.002 & -0.558 \\
5000 & PHM & 0.367 & 0.0028 & $\simeq0$ & -0.556 \\
\end{tabular}
\end{ruledtabular}
\end{table}

%% file: tables/recoveries.tex
\squeezetable
\begin{table*}[tbp]
\caption{\label{tab:recoveries}The five multi-start points.  Columns:
$\|\delta h\|/\|h\|$; residual of the injected template after extrinsic
alignment; linearization remainder $R$ of the maximum-likelihood full-difference linear shift [Eq.~\eqref{eq:cv}];
residual at the linearly shifted parameters (``outside'' when the shift leaves
the search domain of the fits); best multi-start residual and the number of starts that end
within $\Delta\chi^2=1$ of the best; residual, candidate diagnostic $B_{\rm cand}$, and whitened gradient
after the continued fit (a dagger marks a fit that does not meet the
local tests, a double dagger a discontinuity-limited fit). The candidate diagnostic is not a certified significance bound.}
\begin{ruledtabular}
\begin{tabular}{ccccccccccc}
$M$ & $\rho$ & $\frac{\|\delta h\|}{\|h\|}$ & $\rho_{\rm res}^{\rm inj}$ & $R$ &
$\rho_{\rm res}^{\rm CV}$ & $\rho_{\rm res}^{\rm ms}$ & $n_{\rm near}$ & $\rho_{\rm res}^{\rm fit}$ & $B_{\rm cand}$ & $g_w$\\
\hline
500 & $10^{-12}$ & 0.477 & 5.89 & 22.7 & 15.2 & 0.94 & 2/4 & 0.90 & 5.82 & 0.009\\
1000 & $10^{-12}$ & 0.336 & 9.93 & 50.0 & 34.0 & 1.79 & 2/4 & 1.79$^{\ddagger}$ & 9.77 & 0.023\\
2000 & $3\times10^{-12}$ & 0.343 & 21.57 & 91.5 & 54.1 & 7.06 & 1/4 & 7.06$^{\ddagger}$ & 20.38 & 1.363\\
5000 & $3\times10^{-12}$ & 0.100 & 14.64 & 19.8 & 12.8 & 7.68 & 1/4 & 7.59 & 12.52 & 0.010\\
5000 & $10^{-10}$ & 0.423 & 57.61 & -- & outside & 35.15 & 1/4 & 35.12$^{\dagger}$ & 45.66 & 4.027\\
\end{tabular}
\end{ruledtabular}
\end{table*}